\documentclass[11pt]{article}
\usepackage[margin=1in]{geometry}
\usepackage{graphicx}
\usepackage{amsmath,amssymb}
\usepackage{url}
\usepackage{subcaption}
\usepackage[percent]{overpic}

\title{Interpretable Parameter-Space Mapping of Multiplexed Coding in a Two-Compartment Burst-Propagation Model}

\author{
Yusheng Huang\\
Chongqing University of Posts and Telecommunicatio, Chongqing, China\\
Correspondence: \texttt{Zhiqiang Zhao}
}

\date{}
\begin{document}

\maketitle
\begin{abstract}
Single neurons can support multiplexed coding by transforming somatic and dendritic inputs into distinct output statistics, but the parameter regimes that preserve this coding remain difficult to identify because reduced compartmental models exhibit nonlinear interactions among input, noise, and coupling parameters. Here, we combined a two-compartment burst-propagation model (BPM) with interpretable regression-based parameter-space mapping to study how input and coupling parameters shape multiplexing.

Multiplexing was quantified by combining the correspondence between somatic input and event-related output with the correspondence between dendritic input and burst-related output. Using a phase-excluded dataset of 990 complete simulated parameter configurations, we compared stepwise regression, CART, MARS, Random Forests, and TreeNet models. Nonlinear ensemble models outperformed simpler alternatives, indicating a strongly nonlinear multiplexing response surface. Although Random Forests achieved the highest predictive performance, TreeNet provided comparable performance while supporting interpretable variable-importance, partial-dependence, and interaction analyses.

TreeNet identified active coupling to the dendrite $c_d$, dendritic input amplitude $I_{d,0}$, and active coupling to the soma $g_s$ as the dominant predictors of multiplexing. The fitted response surface showed that high multiplexing was confined to an intermediate regime with moderate dendritic drive and restrained active coupling to the dendrite. Across the sampled parameter space, stronger soma--dendrite voltage correlation was associated with lower multiplexing performance. These results suggest that effective multiplexing in the BPM is not maximized by strongest coupling or complete independence, but by a balanced regime in which somatic and dendritic compartments remain partially coordinated yet functionally distinguishable.
\end{abstract}

%----------------------------------------------------------------------
\section{Introduction}

Neurons do not simply sum their inputs and emit spikes. In many cell types, dendrites and the soma contribute differently to information processing, allowing single neurons to transform multiple input streams through compartment-specific dynamics \cite{koch1999biophysics,stuart2015dendritic,london2005dendritic}. Dendrites can support local nonlinear events, including regenerative depolarizations and dendritic spikes, while somatic and axonal output reflects the integration of these signals into action potentials \cite{magee2000dendritic,schiller2000nmda,major2013active,stuart1994active}. This division of labor motivates the idea that single neurons can support multiplexed coding, in which different input components are preferentially expressed through distinct output statistics such as events and bursts \cite{naud2018sparse,rezaei2023synchrony}.

Multiplexing, however, cannot be explained by compartmental separation alone. Effective spike--burst multiplexing requires both functional distinction between compartments and sufficient cross-compartment interaction. If interaction is too weak, dendritic drive may be only weakly reflected in burst-related output. If interaction is too strong, somatic and dendritic activity may become overly correlated, reducing the ability of event- and burst-related output statistics to separately track somatic and dendritic inputs \cite{naud2018sparse,payeur2019classes,larkum2013cellular}. The central question is therefore how input strength, noise, and coupling parameters jointly determine the regime in which multiplexed coding remains effective.

Reduced two-compartment models provide a useful framework for this question because they preserve key features of compartment-specific processing while remaining tractable for systematic parameter exploration \cite{rall1964dendritic,pinsky1995intrinsic,koch1998methods,gerstner2014neuronal}. In this study, we use a burst-propagation model (BPM) that includes passive coupling, active coupling to the soma, active coupling to the dendrite, adaptation, compartment-specific input, and spike--burst output \cite{naud2014noise,naud2018sparse,payeur2019classes}. Even in this reduced setting, the relevant parameter space is nonlinear: changes in input amplitude, noise, or coupling strength need not act independently, and their combined effects are difficult to infer from isolated one-parameter sweeps.

Machine-learning approaches are increasingly used to emulate, infer, or accelerate conductance-based neuron models, including Hodgkin--Huxley-type and multicompartment systems \cite{tanoh2025multicompartment,centofanti2024operatorlearning}. The present work is complementary to these studies. Rather than learning full voltage trajectories or estimating hidden biophysical parameters from recordings, we use machine learning to map how control parameters of a reduced two-compartment model organize a specific computational output: spike--burst multiplexing. In this framework, the BPM defines the dynamical system, whereas TreeNet provides an interpretable response-surface approximation of the simulation-derived mapping from model parameters to the multiplexing metric \cite{friedman2001greedy,natekin2013gradient}.

The choice of TreeNet was motivated by both predictive performance and interpretability. On the same phase-excluded BPM dataset, test $R^2$ increased from 51.25\% for MARS, 52.10\% for CART, and 56.85\% for stepwise regression to 71.85\% for TreeNet and 75.03\% for Random Forests. Thus, nonlinear ensemble models were needed to capture the parameter--multiplexing relationship. Although Random Forests achieved the highest predictive accuracy, TreeNet was selected as the main response-surface model because it provided strong performance while directly supporting variable-importance analysis, one-predictor partial dependence plots, and two-predictor interaction surfaces.

Using this framework, we ask which input and coupling parameters most strongly determine multiplexing and how multiplexing varies with soma--dendrite voltage coordination across the BPM parameter space. TreeNet identifies active coupling to the dendrite $c_d$, dendritic input amplitude $I_{d,0}$, and active coupling to the soma $g_s$ as the dominant predictors of multiplexing, with relative importances of 100\%, 85.3\%, and 84.7\%, respectively. The fitted response surface localizes high multiplexing to a restricted regime with low-to-moderate $c_d$ below roughly 1500 and intermediate $I_{d,0}$ values of approximately 200--500. Across the sampled parameter space, multiplexing decreases as soma--dendrite voltage correlation increases ($r=-0.58$), supporting the view that effective multiplexing is favored not by maximal coupling or complete independence, but by an intermediate regime in which dendritic and somatic compartments remain functionally distinguishable while still influencing one another.

%-------------------------------------------------------------------------%
\section{Model and Methods}

\subsection{Burst-propagation model}

To study how input and coupling parameters shape multiplexed coding, we used a reduced two-compartment burst-propagation model (BPM) consisting of a somatic compartment and a dendritic compartment. Reduced compartmental models provide a tractable way to represent dendrite--soma interactions while preserving key features of neuronal input--output dynamics \cite{rall1964dendritic,koch1999biophysics,pinsky1995intrinsic,gerstner2014neuronal}. The model was designed to retain the minimal ingredients needed to capture compartment-specific input integration, active coupling to the soma, active coupling to the dendrite, and adaptation in both compartments. These ingredients are motivated by experimental and theoretical work showing that dendrites can support nonlinear local integration, active propagation, and burst-related computation \cite{stuart1997action,london2005dendritic,major2013active,naud2018sparse,payeur2019classes}.

The somatic membrane potential $V_s$ evolved according to
\begin{equation}
\dot{V}_s
=
-\frac{1}{\tau_s}(V_s - E_L)
+
\frac{1}{C_s}
\left[
g_s f(V_d)
+
\frac{g_c}{p}(V_d - V_s)
+
I_s(t)
+
\xi_s(t)
-
w_s
\right],
\label{eq:bpm_soma}
\end{equation}
with somatic adaptation
\begin{equation}
\tau_{w_s}\dot{w}_s = -w_s + b\tau_{w_s}S(t).
\label{eq:bpm_ws}
\end{equation}

The dendritic membrane potential $V_d$ evolved according to
\begin{equation}
\dot{V}_d
=
-\frac{1}{\tau_d}(V_d - E_L)
+
\frac{1}{C_d}
\left[
g_d f(V_d)
+
\frac{g_c}{1-p}(V_s - V_d)
+
c_d (K \ast S)(t)
+
I_d(t)
+
\xi_d(t)
-
w_d
\right],
\label{eq:bpm_dend}
\end{equation}
with dendritic adaptation
\begin{equation}
\tau_{w_d}\dot{w}_d = -w_d + a(V_d - E_L).
\label{eq:bpm_wd}
\end{equation}

The nonlinear dendritic activation term was
\begin{equation}
f(V_d)=\frac{1}{1+\exp\!\left(\frac{E_d - V_d}{D_d}\right)}.
\label{eq:bpm_nonlinearity}
\end{equation}
This reduced nonlinear term captures the effective influence of active dendritic mechanisms without explicitly modeling all channel-level details \cite{schiller2000nmda,major2013active,payeur2019classes}.

A somatic spike was emitted when $V_s$ crossed the threshold $V_T$, after which the somatic voltage was reset to $V_r$. This threshold-and-reset formulation follows standard reduced spiking-model conventions \cite{gerstner2014neuronal,naud2008firing}. The somatic spike train was represented as
\begin{equation}
S(t)=\sum_i \delta(t-t_i),
\end{equation}
where $t_i$ denotes the time of the $i$th somatic spike.

In this model, $g_c$ denotes passive electrical coupling between soma and dendrite, implemented as an ohmic coupling term proportional to the voltage difference between compartments. The dimensionless factor $p\in(0,1)$ was used as an impedance-mismatch weighting factor that distributes the passive coupling asymmetrically between the somatic and dendritic equations. Specifically, the passive coupling entered the somatic equation as $g_c(V_d-V_s)/p$ and the dendritic equation as $g_c(V_s-V_d)/(1-p)$. Thus, smaller values of $p$ increase the effective passive coupling term acting on the soma, whereas smaller values of $1-p$ increase the effective passive coupling term acting on the dendrite. Unless otherwise stated, $p=0.5$ and $g_c=2.1$ were held fixed during the TreeNet analysis.

The parameter $g_s$ scales the active coupling to the soma, such that dendritic depolarization can exert an additional nonlinear influence on the somatic compartment beyond passive resistive coupling. The parameter $c_d$ scales the active coupling to the dendrite through the spike-triggered term $(K \ast S)(t)$ and therefore controls the strength of somatic-spike-history-driven active feedback onto the dendritic compartment. Thus, $g_c$, $g_s$, and $c_d$ represent passive coupling, active coupling to the soma, and active coupling to the dendrite, respectively. This distinction is important because the present study examines how compartment-specific input and active cross-compartment coupling shape multiplexed coding under a fixed passive-coupling setting.

Unless otherwise stated, simulations used the default parameter set
$E_L=-70$ mV,
$V_T=-50$ mV,
$V_r=-70$ mV,
$\tau_s=16$ ms,
$\tau_d=7$ ms,
$C_s=370$ pF,
$C_d=170$ pF,
$\tau_{w_s}=100$ ms,
$\tau_{w_d}=30$ ms,
$b=200$ pA,
$a=13$ nS,
$E_d=-38$ mV,
$g_c=2.1$ pA/mV,
$g_d=1200$ pA,
and $D_d=6$ mV.

\subsection{Input protocols and parameter space}

The somatic and dendritic compartments received compartment-specific square-wave input currents, denoted by $I_s(t)$ and $I_d(t)$. These inputs were used to emulate temporally structured drive to the two compartments while allowing their amplitudes and relative timing to be controlled independently. Compartment-specific input is a useful reduced representation because dendrites and soma can receive distinct input streams and participate differently in input integration \cite{london2005dendritic,larkum2009synaptic,larkum2013cellular,francioni2022rethinking}. The somatic input alternated between a baseline level $I_{s,\mathrm{base}}$ and a high level $I_{s,0}$ with period $T_s=200$ ms and low-state ratio $0.5$. The dendritic input alternated between $I_{d,\mathrm{base}}$ and $I_{d,0}$ with period $T_d=200$ ms and low-state ratio $0.4$. A phase-shift parameter $\phi \in [0,1]$ controlled the temporal offset between dendritic and somatic input cycles. 

Background fluctuations were modeled as compartment-specific stochastic input noise. In the numerical implementation, these fluctuations were generated as independent Ornstein--Uhlenbeck processes added to the soma and dendrite, respectively. Stochastic input fluctuations are biologically relevant because neurons operate in noisy and fluctuating conductance states \cite{destexhe2003high,faisal2008noise}. The noise amplitude was controlled by the parameter $\sigma$, and the noise relaxation rate was fixed at $\alpha=1$ unless otherwise noted. The inclusion of somatic input, dendritic input, and background noise was intended to probe how different input conditions shape compartment-specific coding under more realistic fluctuating conditions.

The model was simulated using an Euler--Maruyama-type discretization with time step $\Delta t=0.1$ ms for a total duration of $600$ ms \cite{higham2001algorithmic}. For each parameter configuration, we simulated a population of independent two-compartment model neurons and aggregated the resulting spike and burst statistics at the population level. Each parameter configuration was evaluated using a fixed population size $N_{\mathrm{cells}}=8000$ throughout dataset generation.

In the numerical implementation, the stochastic input terms were generated as independent Ornstein--Uhlenbeck processes,
\begin{equation}
\xi_{n+1}=\xi_n-\alpha \xi_n \Delta t+\sigma\sqrt{2\alpha}\sqrt{\Delta t}\,z_n,
\end{equation}
where $z_n$ is a standard normal random variable and $\alpha=1$. The spike-history term $(K\ast S)(t)$ was implemented as a finite rectangular window rather than by recomputing a full convolution at every time step. Specifically, the implementation counted somatic spikes occurring between approximately $0.5$ and $2.5$ ms before the current time, so that this term provided a delayed somatic-spike-history signal to the dendritic compartment.

Although the input protocol allowed a phase-shift parameter $\phi$, the final TreeNet analysis reported here used the phase-excluded dataset. The phase shift was treated as a stimulus-protocol variable rather than as a TreeNet predictor because it directly controls the temporal overlap and correlation structure between the somatic and dendritic input streams. Including $\phi$ would therefore make the fitted response surface strongly reflect the imposed timing relationship between inputs, whereas the goal of the present analysis was to identify how input amplitudes, noise level, and active cross-compartment coupling parameters shape multiplexing under a fixed input-timing protocol. Thus, the TreeNet analysis focused on $\sigma$, $I_{d,0}$, $I_{s,0}$, $g_s$, and $c_d$.

Our goal was not to infer morphology-dependent variation, but to map how control parameters of the reduced model shape multiplexing performance. Accordingly, the parameter-space analysis focused on five BPM parameters most directly related to compartment-specific drive and active cross-compartment interaction: dendritic input amplitude $I_{d,0}$, somatic input amplitude $I_{s,0}$, noise amplitude $\sigma$, active coupling to the soma $g_s$, and active coupling to the dendrite $c_d$. Other BPM parameters, including the passive coupling $g_c$, were held fixed during TreeNet fitting unless otherwise stated.

The compiled parameter-response table initially contained $1000$ simulated parameter configurations. Rows with undefined output metrics, caused by degenerate output traces for which Pearson correlations could not be computed, were excluded before TreeNet fitting, leaving $990$ complete observations. The sampled ranges of the five TreeNet predictors are summarized in Table~\ref{tab:treenet_predictors}. The complete cleaned dataset used for TreeNet fitting is provided as Supplementary Data 1.

\begin{table}[htbp]
\centering
\caption{Predictors used in the TreeNet parameter-space mapping. The final cleaned phase-excluded dataset contained $990$ complete observations after excluding rows with undefined correlation-based output metrics.}
\label{tab:treenet_predictors}
\begin{tabular}{llll}
\hline
Predictor & Meaning & Sampled range & Unit \\
\hline
$\sigma$ & Noise amplitude & $100.61$--$999.24$ & pA \\
$I_{d,0}$ & Dendritic input amplitude & $102.43$--$998.19$ & pA \\
$I_{s,0}$ & Somatic input amplitude & $300.56$--$999.68$ & pA \\
$g_s$ & Active coupling to the soma & $4.38$--$4999.96$ & pA-equivalent model units \\
$c_d$ & Active coupling to the dendrite & $4.57$--$4996.72$ & pA-equivalent model units \\
\hline
\end{tabular}
\end{table}

Each sampled parameter configuration produced one output sample in the machine-learning dataset. For each such sample, we computed summary measures of event coding, burst coding, and soma--dendrite coordination, as described below.

\subsection{Simulation outputs and multiplexing metrics}

From each simulation, we extracted spike times, event onsets, burst onsets, event rate (ER), burst rate (BR), burst fraction (BF), and soma--dendrite voltage correlation. Because the model was used to study multiplexed coding at the population level, output statistics were computed from population spike trains and aligned to the compartment-specific input signals. The use of event and burst statistics is motivated by work showing that bursts can provide a separate coding channel from isolated events or spikes \cite{naud2018sparse,Vercruysse2021}.

A spike was defined as any threshold crossing of the somatic voltage $V_s$. Events and bursts were then identified from the somatic spike train using an interspike-interval rule consistent with the numerical implementation. Specifically, the first spike of a cluster was labeled as an event onset. If the following spike occurred within $15$ ms of that first spike, the event was classified as a burst onset; otherwise it was classified as a singlet event. Bursts were counted once at their onset, and additional spikes within the same burst window were not counted as separate event onsets. In this way, ER quantified the occurrence of event onsets, while BR quantified the occurrence of burst onsets.

Population output was binned at 1-ms resolution. Let $\mathrm{ER}(t)$ denote the event count per bin and $\mathrm{BR}(t)$ the burst-onset count per bin across the simulated population. Burst fraction was defined as
\begin{equation}
\mathrm{BF}(t)=
\begin{cases}
\frac{\mathrm{BR}(t)}{\mathrm{ER}(t)}, & \mathrm{ER}(t)>0,\\[4pt]
0, & \mathrm{ER}(t)=0.
\end{cases}
\label{eq:bf}
\end{equation}

To quantify multiplexing, we used a metric that combines how strongly somatic input is reflected in event-related output and how strongly dendritic input is reflected in burst-related output. This operational definition follows the idea that multiplexed neural codes can distribute different input components across distinct output statistics \cite{naud2018sparse,rezaei2023synchrony}. After converting the input traces to the same effective temporal resolution as the output statistics, we computed
\begin{equation}
\rho_{s} = \mathrm{Corr}\!\left(\mathrm{ER}(t), I_s(t)\right),
\qquad
\rho_{d} = \mathrm{Corr}\!\left(\mathrm{BF}(t), I_d(t)\right),
\end{equation}
where $\mathrm{Corr}(\cdot,\cdot)$ denotes the Pearson correlation coefficient. The multiplexing metric was then defined as
\begin{equation}
M = \frac{\rho_s + \rho_d}{2}.
\label{eq:multiplex_metric}
\end{equation}

This metric is high when event output preferentially tracks somatic drive and burst-related output preferentially tracks dendritic drive, which corresponds to effective compartment-specific multiplexing in the reduced model.

To quantify soma--dendrite coordination, we computed the voltage correlation between the somatic and dendritic membrane potentials for each neuron:
\begin{equation}
\rho_{V}^{(n)} = \left| \mathrm{Corr}\!\left(V_s^{(n)}(t), V_d^{(n)}(t)\right) \right|,
\end{equation}
where $n$ indexes neurons in the simulated population. Absolute soma--dendrite voltage correlation is used here as an operational measure of cross-compartment coordination, consistent with studies that use simultaneous somatic and dendritic signals to quantify compartmental co-fluctuation \cite{voigts2020somatic,francioni2022rethinking}. The absolute value was used because our goal was to quantify the strength of cross-compartment coordination rather than the sign of the correlation. The population-level voltage-correlation measure was then defined as
\begin{equation}
\rho_V = \frac{1}{N_{\mathrm{cells}}}\sum_{n=1}^{N_{\mathrm{cells}}}\rho_{V}^{(n)}.
\label{eq:voltage_corr}
\end{equation}

To reduce edge effects associated with initialization and termination, the first and last $100$ ms of the simulation were excluded when computing correlation-based summary measures.

\subsection{Regression model comparison and model selection}

To assess whether a nonlinear response-surface model was warranted, we compared several regression approaches on the same cleaned phase-excluded BPM dataset. The response variable was the multiplexing metric $M$, and all candidate models used the same five predictors: $\sigma$, $I_{d,0}$, $I_{s,0}$, $g_s$, and $c_d$. The compared models included stepwise multiple regression, CART regression, MARS regression, Random Forests regression, and TreeNet regression. All model comparisons were performed in Minitab using the same $990$ complete observations after excluding rows with undefined correlation-based output metrics.

Predictive performance was summarized using the Minitab-reported out-of-sample $R^2$ for each model class. This comparison was used to assess whether the parameter--multiplexing relationship was adequately captured by linear or single-tree models, or whether nonlinear ensemble models were required. Because the goal was response-surface interpretation rather than exhaustive algorithm optimization, Random Forests were treated as a predictive benchmark, whereas TreeNet was selected as the main interpretable model for variable-importance, partial-dependence, and interaction analyses.

\subsection{TreeNet regression and model interpretation}

We then used TreeNet to characterize the nonlinear mapping from BPM parameters to multiplexing performance. TreeNet is a gradient-boosted regression-tree method that iteratively improves prediction accuracy by fitting successive trees to residual errors from the current ensemble \cite{friedman2001greedy,natekin2013gradient}. TreeNet was used as an interpretable response-surface approximation of the BPM-generated parameter space, not as a replacement for the mechanistic model.

\begin{figure}[htbp]
    \centering
    \includegraphics[width=1\textwidth]{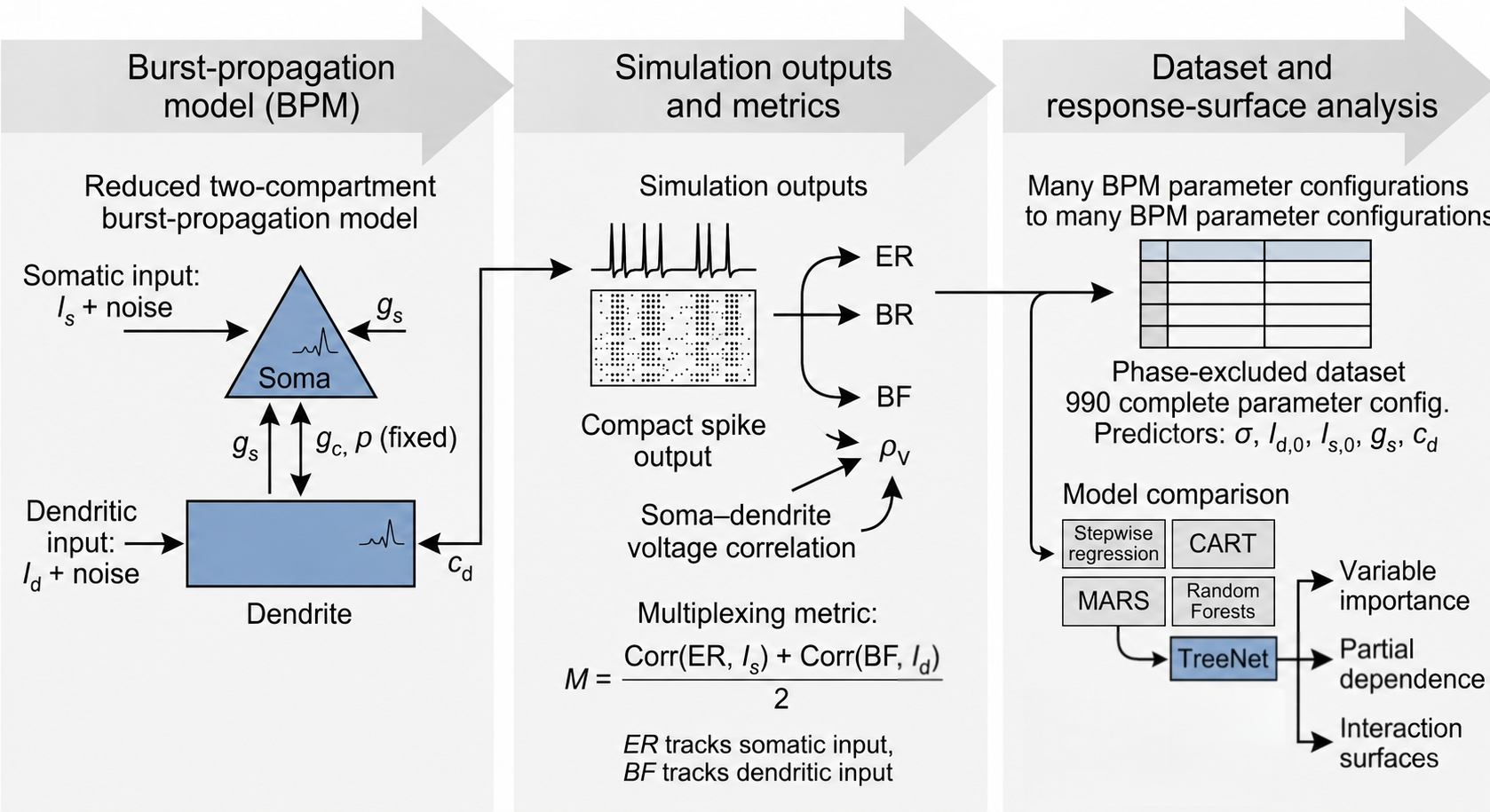}
    \caption{Overview of the BPM simulation and response-surface analysis pipeline. 
    (A) The reduced two-compartment burst-propagation model receives compartment-specific somatic and dendritic inputs with independent noise. Passive soma--dendrite coupling is controlled by fixed parameters $g_c$ and $p$, while active coupling to the soma and dendrite is controlled by $g_s$ and $c_d$, respectively. 
    (B) Population spike trains are converted into event rate, burst rate, burst fraction, and soma--dendrite voltage correlation. The multiplexing metric combines the correspondence between event-related output and somatic input with the correspondence between burst-related output and dendritic input. 
    (C) The cleaned phase-excluded dataset contains 990 complete parameter configurations and is used for regression model comparison and TreeNet response-surface interpretation.}
    \label{fig:workflow}
\end{figure}

Algorithmically, TreeNet follows the standard gradient-boosting procedure \cite{friedman2001greedy,natekin2013gradient}. First, the ensemble prediction is initialized with a constant model,
\begin{equation}
F_0(x)=\arg\min_c \sum_{i=1}^{N} L(y_i,c),
\end{equation}
which, under squared-error loss, reduces to the mean of the response values. At boosting iteration $m=1,\dots,M$, pseudo-residuals are computed for each sample as
\begin{equation}
r_{im}=-\left.\frac{\partial L\bigl(y_i,F(x_i)\bigr)}{\partial F(x_i)}\right|_{F(x)=F_{m-1}(x)}.
\end{equation}
A regression tree $h_m(x)$ is then fitted to the residual targets $\{(x_i,r_{im})\}_{i=1}^{N}$, and the ensemble is updated according to
\begin{equation}
F_m(x)=F_{m-1}(x)+\nu h_m(x),
\end{equation}
where $\nu\in(0,1]$ is the learning rate. This sequential updating process allows the boosted model to capture nonlinear effects and predictor interactions that are difficult to summarize using isolated one-parameter sweeps alone.

In the present application, the predictor vector for each sample was
\begin{equation}
x = (I_{d,0}, I_{s,0}, \sigma, g_s, c_d),
\end{equation}
and the response variable was the multiplexing metric $M$. Thus, TreeNet learned a regression mapping
\begin{equation}
f:\mathbb{R}^{5}\rightarrow\mathbb{R},
\end{equation}
from BPM parameter configurations to multiplexing performance. This formulation is important because the present study concerns parameter-space organization rather than morphological descriptors. TreeNet was therefore used to identify dominant control parameters, summarize marginal trends, and visualize interaction-dependent coding regimes within the BPM.

The TreeNet analysis was performed in Minitab using squared-error loss. Model validation was carried out using 5-fold cross-validation, and the optimal number of trees was selected by maximizing $R^2$, following the TreeNet regression workflow implemented in Minitab \cite{minitab_treenet}. The fitted model used a learning rate of 0.1, a subsample fraction of 0.7, a maximum of 6 terminal nodes per tree, a minimum terminal node size of 3, and all 5 predictors were available for node splitting. The compiled dataset contained 990 rows, and a total of 300 trees were grown, with an optimal ensemble size of 258 trees. These settings allowed the model to capture nonlinear predictor interactions while maintaining regularization against overfitting.

To interpret the fitted model, we examined three complementary outputs. First, relative variable importance was used to rank the predictors according to their contribution to the fitted response surface. Second, one-predictor partial dependence plots were used to summarize how the fitted multiplexing metric changed as one predictor varied while model predictions were averaged over the empirical distribution of the remaining predictors. Third, two-predictor partial dependence plots were used to visualize interaction-dependent regions of high and low multiplexing in the BPM parameter space. In this way, TreeNet was used to move beyond isolated parameter sweeps and to characterize multiplexing as a structured nonlinear function of multiple interacting control parameters.

\subsection{Statistical analysis and reproducibility}

All BPM simulations, preprocessing steps, and post hoc statistical analyses were performed in Python 3. Unless stated otherwise, correlation coefficients were Pearson correlations. Linear relationships between the multiplexing metric and voltage correlation were summarized using ordinary least-squares regression.

Because the model included stochastic input fluctuations, each parameter configuration was evaluated using a population of independently simulated neurons, and all summary statistics reported in the main text were computed from population-aggregated output. This procedure reduced dependence on any single noise realization and provided a more stable estimate of the coding regime associated with each parameter configuration.

%------------------------------------------------------------------------

\section{Results}

\subsection{Nonlinear ensemble models better approximate the multiplexing response surface}

We first asked whether the relationship between BPM control parameters and multiplexing performance could be captured by regression models of different complexity. All candidate models were fitted to the same phase-excluded dataset of 990 complete parameter configurations, using the same response variable, the multiplexing metric $M$, and the same five predictors: $\sigma$, $I_{d,0}$, $I_{s,0}$, $g_s$, and $c_d$.

Model comparison showed that nonlinear ensemble methods outperformed simpler alternatives. Random Forests achieved the highest Minitab-reported validation $R^2$ of 75.03\% with MAD of 0.0614, while TreeNet achieved comparable performance with validation $R^2$ of 71.85\% and MAD of 0.0647. In contrast, stepwise regression, CART, and MARS achieved lower validation $R^2$ values of 56.85\%, 52.10\%, and 51.25\%, respectively.

Because the goal of the present study was not prediction alone, but interpretable response-surface analysis, Random Forests were treated as a predictive benchmark, whereas TreeNet was selected as the main model for parameter-space interpretation. TreeNet provided strong predictive performance while directly supporting relative variable importance, one-predictor partial dependence plots, and two-predictor interaction surfaces.

\begin{table}[htbp]
\centering
\caption{Comparison of candidate regression models fitted to the same 990-row BPM parameter-response dataset. Random Forests achieved the highest predictive performance, whereas TreeNet was selected for the main response-surface analysis because it combined strong predictive performance with interpretable variable-importance and partial-dependence outputs.}
\label{tab:model_comparison}
\begin{tabular}{lll}
\hline
Model & Validation $R^2$ (\%) & MAD \\
\hline
Random Forests & 75.03 & 0.0614 \\
TreeNet & 71.85 & 0.0647 \\
Stepwise regression & 56.85 & 0.0798 \\
CART & 52.10 & 0.0842 \\
MARS & 51.25 & 0.0854 \\
\hline
\end{tabular}
\end{table}

Cross-validation selected an optimal ensemble size of $258$ trees out of $300$ trees grown. At this ensemble size, TreeNet achieved a training $R^2$ of $91.52\%$ and a validation $R^2$ of $71.85\%$. The difference between training and validation performance indicates that the model captured substantial structure in the training data while retaining moderate generalization to unseen configurations. Together with the model-comparison results, this supported the use of TreeNet as an interpretable nonlinear response-surface approximation for the BPM parameter space. 

\begin{figure}[htbp]
    \centering
    \includegraphics[width=0.48\textwidth]{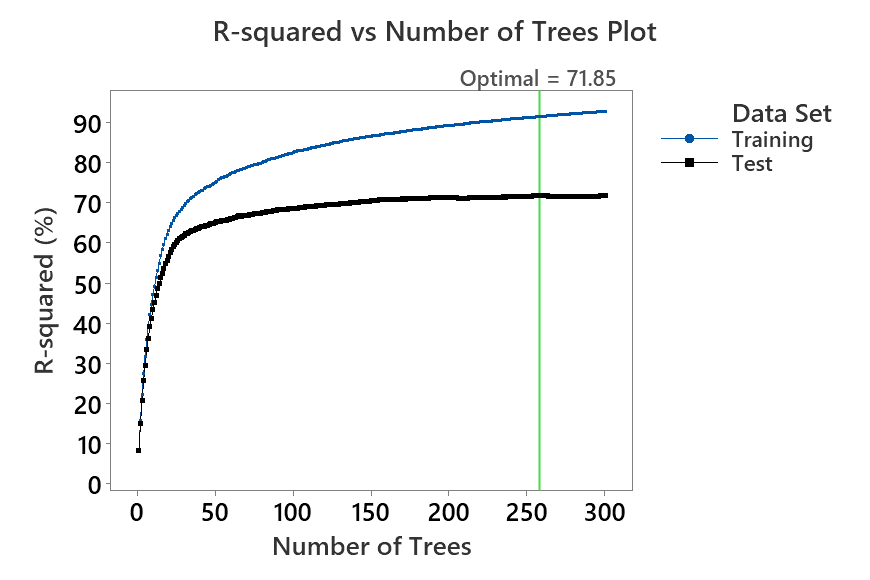}
    \hfill
    \includegraphics[width=0.48\textwidth]{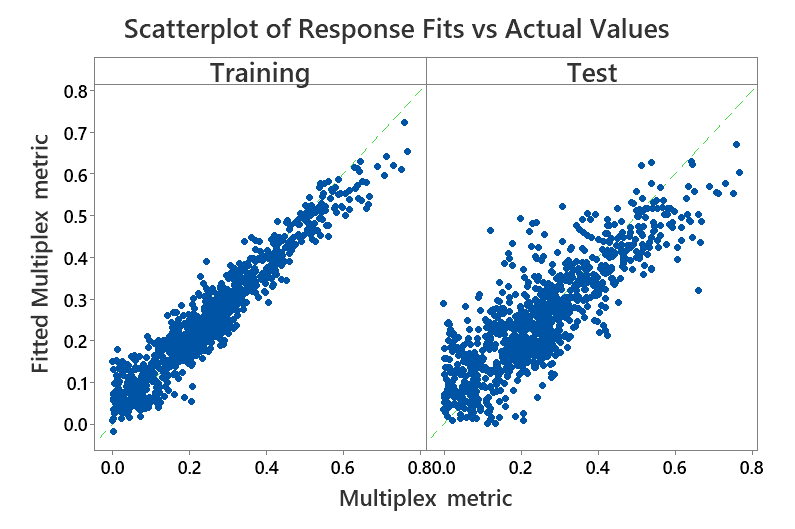}
    \caption{TreeNet approximation of the BPM multiplexing response surface.Left figure indicate cross-validated $R^2$ as a function of the number of trees, showing improvement in predictive performance and selection of the optimal ensemble size at 258 trees, while right figure shows predicted versus observed multiplexing metric, showing that the fitted TreeNet model captures the main variation in multiplexing performance across the sampled BPM parameter space.}
    \label{fig:treenet_fit}
\end{figure}

The $R^2$-versus-number-of-trees curve showed that predictive performance increased as trees were added and then reached a plateau near the selected ensemble size (Fig.~\ref{fig:treenet_fit}A). Predicted-versus-observed values further showed that the fitted model tracked the main variation in the multiplexing metric across the sampled parameter space (Fig.~\ref{fig:treenet_fit}B). These results support the use of TreeNet as an interpretable response-surface approximation for the BPM, while leaving the mechanistic interpretation grounded in the underlying two-compartment model.

\subsection{Active coupling to the dendrite and dendritic input dominate TreeNet predictor importance}

\begin{figure}[htbp]
    \centering
    \includegraphics[width=0.8\textwidth]{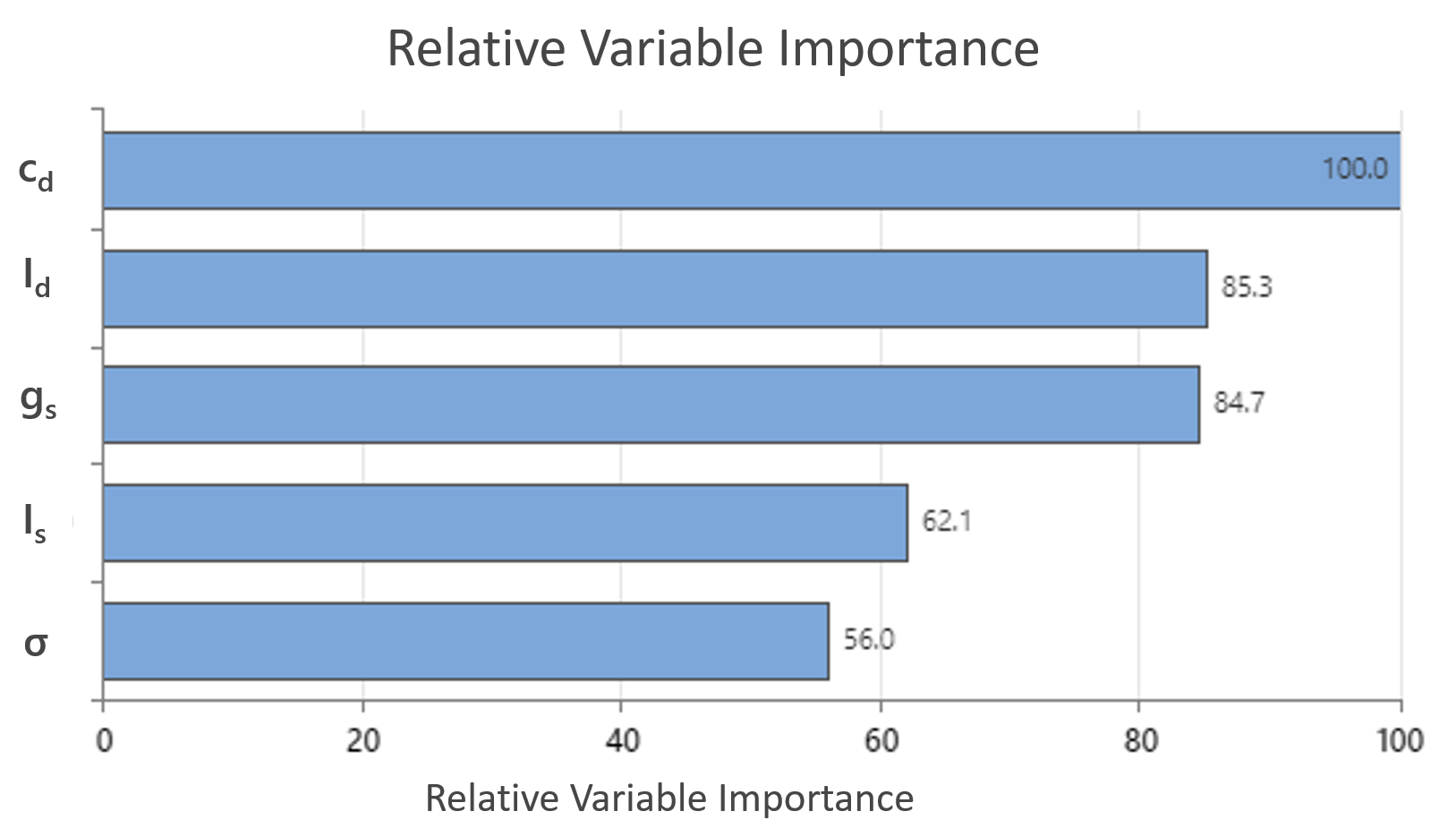}
    \caption{Relative variable importance derived from the TreeNet model applied to the BPM simulation dataset. Relative importance is expressed as percentage improvement with respect to the top predictor. Among the five predictors, active coupling to the dendrite $c_d$ was the most influential, followed by dendritic input amplitude $I_{d,0}$ and active coupling to the soma $g_s$.}
    \label{fig:var_importance}
\end{figure}

We next examined which BPM control parameters contributed most strongly to TreeNet prediction of multiplexing performance. Variable-importance analysis revealed a clear hierarchy among predictors (Fig.~\ref{fig:var_importance}). The strongest contributor was the active coupling to the dendrite $c_d$, which was assigned the maximum relative importance of 100\%. The dendritic input amplitude $I_{d,0}$ was the next most influential predictor, with relative importance 85.3\%, followed closely by the active coupling to the soma $g_s$, with relative importance 84.7\%. In contrast, somatic input amplitude $I_{s,0}$ and background noise amplitude $\sigma$ made smaller contributions, with relative importances of 62.1\% and 56.0\%, respectively.

This ranking indicates that, within the fitted TreeNet response surface, variation in multiplexing was predicted primarily by parameters regulating dendritic drive and active cross-compartment interaction, rather than by somatic drive alone. In particular, the prominence of $c_d$ and $g_s$ suggests that multiplexed coding depends strongly on the strength of active coupling from somatic spike history onto the dendritic compartment and on the strength of active coupling to the soma. The comparatively lower importance of $I_{s,0}$ and $\sigma$ does not imply that these parameters are negligible. Rather, within the sampled regime they contributed less strongly, or more context-dependently, than the parameters governing active compartmental coupling. This result is consistent with the broader interpretation that multiplexing depends on a balance between compartment-specific drive and cross-compartment coordination.

\subsection{Marginal response curves reveal distinct nonlinear effects of individual parameters}

\begin{figure}[htbp]
    \centering
    \includegraphics[width=0.48\textwidth]{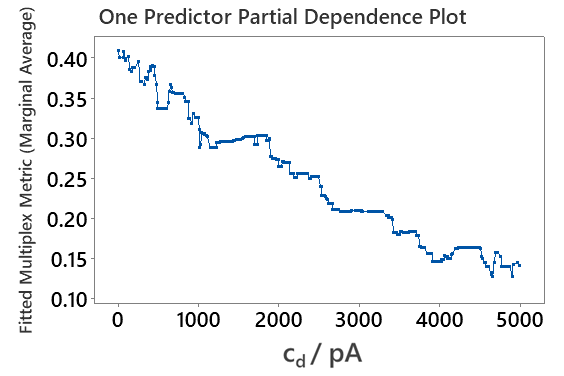}
    \hfill
    \includegraphics[width=0.48\textwidth]{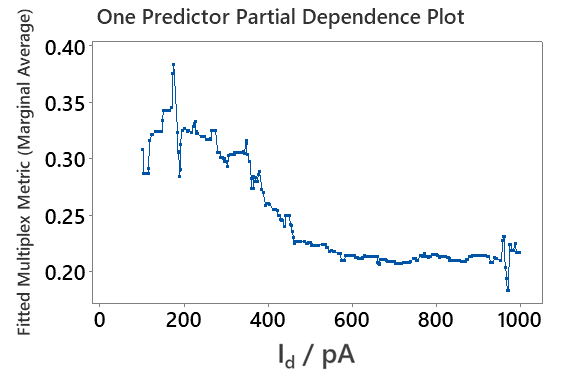}

    \vspace{0.5em}

    \includegraphics[width=0.48\textwidth]{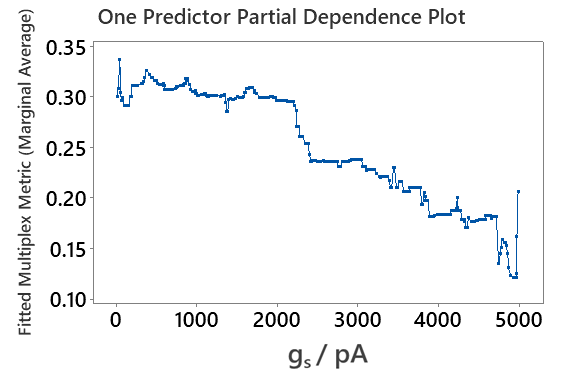}
    \hfill
    \includegraphics[width=0.48\textwidth]{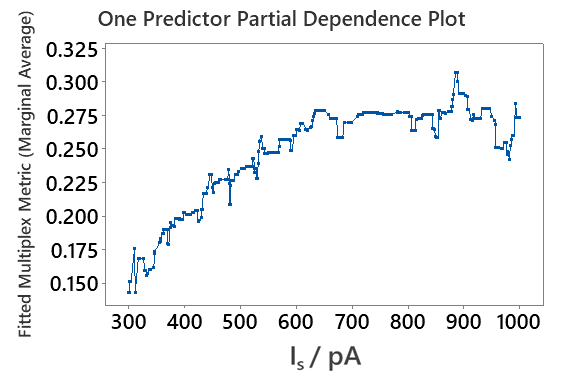}
    \caption{One-predictor partial dependence plots for the fitted TreeNet model. Each y-axis value represents the average fitted multiplexing metric obtained by varying one predictor while averaging model predictions over the empirical distribution of the remaining predictors. Top left indicate active coupling to the dendrite $c_d$. Bottom left indicate active coupling to the soma $g_s$. Bottom right indicate somatic input amplitude $I_{s,0}$. Top Right indicate dendritic input amplitude $I_{d,0}$.}
    \label{fig:marginal_means}
\end{figure}

To visualize how individual predictors shaped the fitted response surface, we next examined one-predictor partial dependence plots (Fig.~\ref{fig:marginal_means}). These curves summarize the average fitted multiplexing metric as one parameter varies while the remaining predictors are averaged over their empirical distribution in the dataset. Thus, the y-axis reflects a marginal model-based prediction rather than a direct average of raw observed responses at a single predictor value.

The fitted multiplexing metric decreased overall with increasing $c_d$, indicating that stronger active coupling to the dendrite generally reduced multiplexing (Fig.~\ref{fig:marginal_means}A). Within the BPM, this trend suggests that excessively strong somatic-spike-driven active feedback onto the dendritic compartment can erode compartment-specific coding by increasing the dependence of dendritic dynamics on somatic spike history. By contrast, lower values of $c_d$ preserved a higher multiplexing metric, consistent with a regime in which dendritic processing remains influenced by somatic history but is not dominated by it.

A similar downward trend was observed for $g_s$ (Fig.~\ref{fig:marginal_means}B). As active coupling to the soma increased, the fitted multiplexing metric declined, indicating that stronger nonlinear dendrite-to-soma influence does not necessarily improve multiplexed coding. Instead, excessively strong active coupling to the soma appears to reduce the effective separation between somatic and dendritic coding channels, thereby weakening the model's ability to preserve compartment-specific representations in its output statistics.

The effect of somatic input amplitude $I_{s,0}$ differed qualitatively from that of the coupling parameters. The marginal mean increased overall with $I_{s,0}$ (Fig.~\ref{fig:marginal_means}C), suggesting that stronger somatic drive tended to improve multiplexing over much of the sampled range. This trend is consistent with the interpretation that event-related output becomes more reliable when somatic drive is sufficiently strong. By contrast, the dendritic input amplitude $I_{d,0}$ showed a non-monotonic relationship with multiplexing (Fig.~\ref{fig:marginal_means}D). At low to moderate values of $I_{d,0}$, the fitted multiplexing metric increased, whereas at higher values it declined. This indicates the existence of an intermediate dendritic-input regime that is favorable for multiplexing. When dendritic drive becomes too strong, the model appears to enter a more saturated regime in which burst-related output no longer selectively reflects dendritic input structure.

Taken together, these marginal response curves show that the BPM does not support multiplexing through uniformly stronger coupling or uniformly stronger input. Instead, the fitted landscape points to a restricted operating regime in which somatic drive is sufficiently strong, dendritic drive remains moderate, and active cross-compartment coupling is limited.

\subsection{Interaction analysis identifies a restricted high-multiplexing regime}

\begin{figure}[htbp]
    \centering
    \includegraphics[width=0.48\textwidth]{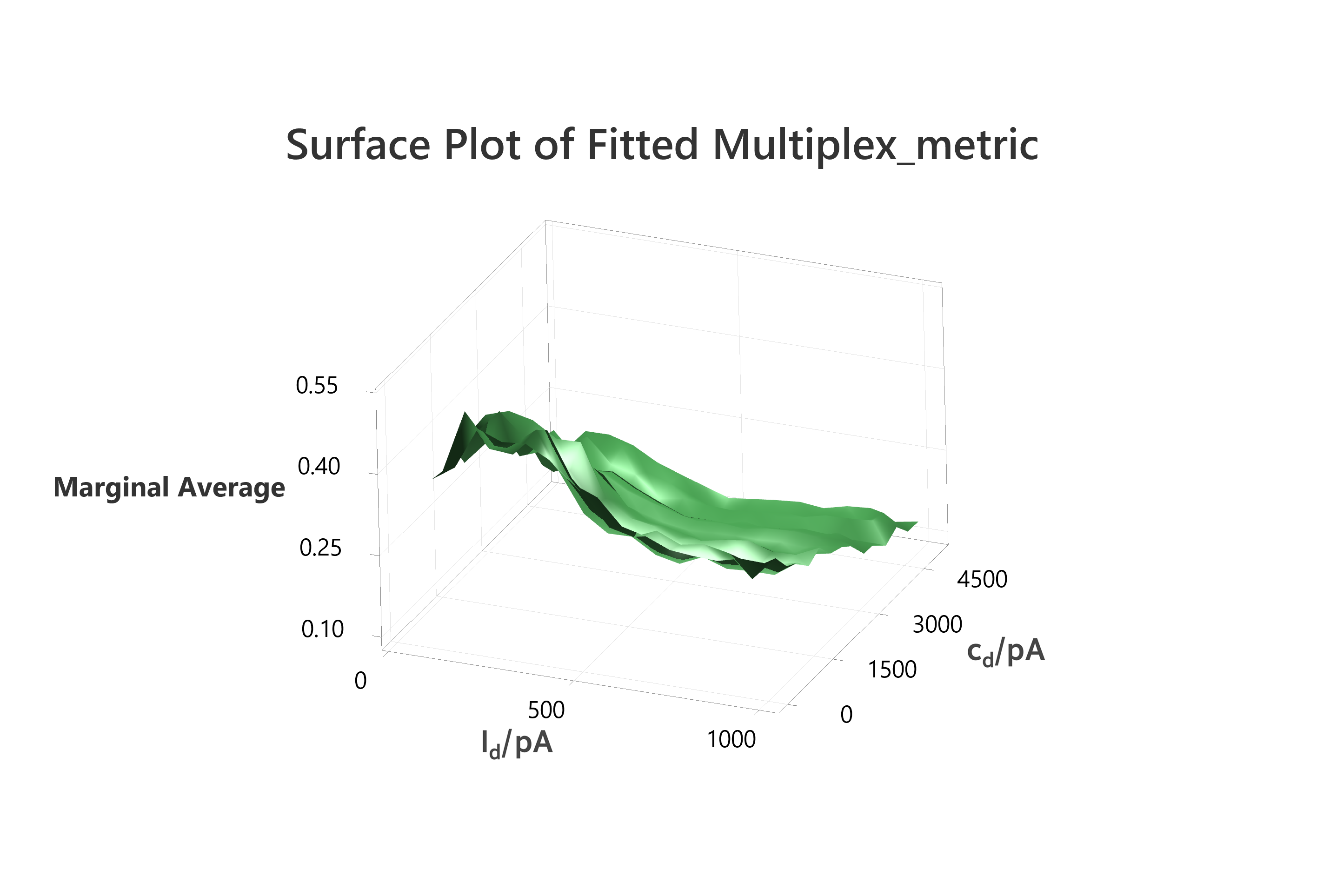}
    \hfill
    \includegraphics[width=0.48\textwidth]{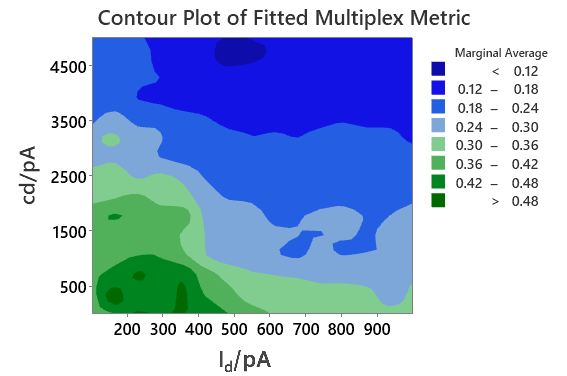}
    \caption{Two-predictor partial dependence plots of the fitted multiplexing metric. Left figure indicate Surface plot showing the joint dependence of the fitted multiplexing metric on active coupling to the dendrite $c_d$ and dendritic input amplitude $I_{d,0}$, while right figure corresponding contour plot highlighting regions of high and low fitted multiplexing. The highest fitted multiplexing values are confined to a restricted regime with low-to-moderate $c_d$ and intermediate $I_{d,0}$.}
    \label{fig:interaction_surface}
\end{figure}

Because the BPM is intrinsically nonlinear, the effect of one parameter cannot in general be interpreted independently of the others. We therefore examined two-predictor partial dependence plots, focusing on the joint effect of $c_d$ and $I_{d,0}$ on the fitted multiplexing metric (Fig.~\ref{fig:interaction_surface}). The resulting interaction surface revealed a confined region of high multiplexing, with fitted values above approximately 0.4, when $c_d$ was low to moderate and $I_{d,0}$ remained within an intermediate range. In particular, the highest region of the response surface occurred when $c_d$ was below roughly 1500 and $I_{d,0}$ lay approximately between 200 and 500.

This pattern indicates that high multiplexing does not arise from maximizing active coupling to the dendrite or from maximizing dendritic drive. Rather, it emerges from a balance in which dendritic input is strong enough to shape burst-related output while active coupling to the dendrite remains sufficiently restrained to preserve compartmental separation. Outside this regime, multiplexing fell off substantially. As $c_d$ increased beyond about 2000, the fitted response surface declined across most values of $I_{d,0}$, supporting the conclusion that stronger active dendritic coupling progressively disrupts compartment-specific coding. Likewise, very high values of $I_{d,0}$ were associated with reduced multiplexing even when $c_d$ remained moderate, consistent with saturation of dendritic influence. The contour map emphasized the same organization: the high-multiplexing region was concentrated in the lower-left portion of the $(c_d, I_{d,0})$ plane, whereas large values of both parameters produced a broad low-multiplexing region.

These interaction results reinforce the main message of the marginal analyses while adding an important constraint: predictor effects are not independent. The BPM supports multiplexing only within a limited parameter window defined jointly by moderate dendritic drive and restrained active coupling to the dendrite.

\subsection{Multiplexing declines as soma--dendrite voltage correlation increases}

\begin{figure}[htbp]
    \centering
    \includegraphics[width=0.8\textwidth]{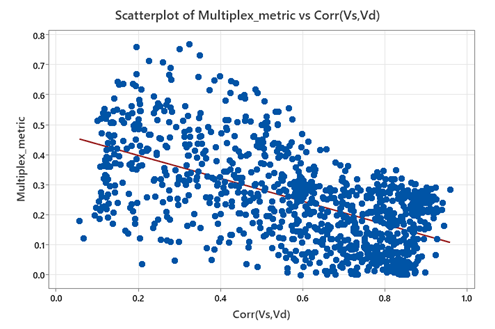}
    \caption{Relationship between the multiplexing metric and soma--dendrite voltage correlation. The fitted regression shows a statistically significant negative association, indicating that stronger cross-compartment coordination is associated with reduced multiplexing performance in the BPM parameter space.}
    \label{fig:corr_vs_multiplex}
\end{figure}

Finally, we asked how multiplexing varied with the degree of cross-compartment coordination. For each parameter configuration, we compared the multiplexing metric with the population-averaged voltage correlation between soma and dendrite (Fig.~\ref{fig:corr_vs_multiplex}). This analysis revealed a statistically significant negative relationship between the two quantities. Specifically, the multiplexing metric decreased as $\mathrm{Corr}(V_s,V_d)$ increased, with correlation coefficient $r=-0.58$, regression slope approximately $-0.38$, and adjusted $R^2 = 33.93\%$ ($p<0.001$).

This result links the parameter-space analysis back to a mechanistic interpretation. Higher voltage correlation reflects stronger voltage correlation between the two compartments, whether driven by passive coupling, active coupling, spike-triggered dendritic feedback, or shared input structure. The observed negative association indicates that excessive coordination is detrimental to multiplexing, presumably because it reduces the effective distinction between somatic and dendritic signals. In contrast, lower or intermediate cross-compartment correlation is associated with better multiplexing performance, consistent with the idea that compartment-specific coding requires partial independence rather than full voltage correlation. Taken together, the TreeNet analysis and the direct simulation summaries support a common interpretation: multiplexing in the BPM is organized by a structured nonlinear parameter landscape, and the most favorable coding regime lies between the extremes of weak interaction and excessive cross-compartment coupling.

%----------------------------------------------------------------------
\section{Discussion}

In this study, we combined a mechanistic burst-propagation model (BPM) with interpretable response-surface modeling to map the parameter space governing multiplexing in a reduced two-compartment neuron model. Rather than treating multiplexing as the consequence of a single control parameter, our results suggest that, within the sampled phase-excluded BPM parameter space, multiplexing is organized by a structured nonlinear interaction landscape. Within the fitted TreeNet response surface, active coupling to the dendrite $c_d$, dendritic input amplitude $I_{d,0}$, and active coupling to the soma $g_s$ were the strongest predictors of the multiplexing metric. Direct simulation summaries further showed that multiplexing declined as the population-averaged absolute soma--dendrite voltage correlation increased. Taken together, these findings support a common interpretation: the BPM supports multiplexing most strongly in a regime of partial cross-compartment coordination, rather than under maximal coupling or complete compartmental independence.

A central result of this study is that parameters governing active cross-compartment interaction were more predictive of multiplexing than somatic drive alone. In particular, the prominence of $c_d$ and $g_s$ indicates that the fitted multiplexing landscape is sensitive to both somatic-spike-history-driven active coupling to the dendrite and active coupling to the soma. This result is mechanistically plausible in the context of the BPM. If dendritic and somatic compartments are too weakly linked, dendritic drive may be only weakly expressed in burst-related output, reducing the model's ability to represent dendritic input through burst-related statistics. Conversely, if active coupling becomes too strong, somatic and dendritic signals may become insufficiently separable, and event- and burst-related output statistics may lose their preferential alignment with somatic and dendritic inputs, respectively. In this sense, multiplexing in the BPM is favored by an intermediate operating regime that preserves both communication and separation between compartments \cite{naud2018sparse,payeur2019classes,larkum2013cellular}.

The marginal response curves and interaction surfaces refine this interpretation. Multiplexing did not improve monotonically with stronger active coupling or stronger dendritic drive. Instead, it was confined to a restricted region of parameter space characterized by moderate dendritic input and restrained active coupling to the dendrite. This result suggests that the BPM does not multiplex by simply amplifying dendritic influence. Rather, it multiplexes when dendritic input is strong enough to shape burst-related output, but not so strong that burst-related output becomes saturated or less selective for dendritic input structure. Likewise, active coupling to the dendrite appears beneficial only within a limited regime; beyond that range, stronger somatic-spike-history-driven active coupling to the dendrite increasingly reduces the separability of compartment-specific signal components. These observations reinforce the view that multiplexing in the BPM is an emergent property of a balanced compartmental regime rather than of maximal activation in either compartment.

The negative relationship between the multiplexing metric and soma--dendrite voltage correlation provides an important bridge between the response-surface analysis and the underlying model dynamics. In the present framework, voltage correlation serves as an operational summary of cross-compartment coordination. Higher values of the population-averaged absolute voltage correlation indicate stronger co-fluctuation between somatic and dendritic membrane potentials. Because the passive coupling strength $g_c$ and the impedance-mismatch weighting factor $p$ were held fixed in the TreeNet dataset, variation in this voltage-correlation measure across parameter configurations should be interpreted as arising from the varied input amplitudes, noise level, active coupling parameters, and the resulting spike-history-dependent dendritic feedback under a fixed passive-coupling setting. The observed inverse relationship between multiplexing and voltage correlation suggests that excessive cross-compartment coordination reduces the model's ability to maintain distinct event- and burst-related coding channels for somatic and dendritic signals. This interpretation is consistent with the broader idea that compartmentalized computation requires neither strict isolation nor complete co-fluctuation, but an intermediate regime in which local dendritic processing remains functionally distinguishable while still influencing spike--burst output \cite{london2005dendritic,larkum2013cellular,francioni2022rethinking}.

Methodologically, this work uses nonlinear ensemble modeling as a response-surface analysis framework for the BPM parameter space. The model comparison showed that nonlinear ensemble methods outperformed linear and single-tree alternatives, indicating that the mapping from BPM control parameters to multiplexing performance was not well captured by simpler regression models. Random Forests achieved the highest predictive accuracy and therefore served as a predictive benchmark. TreeNet was selected for the main analysis because it provided comparable predictive performance while directly supporting relative variable importance, one-predictor partial dependence plots, and two-predictor interaction surfaces \cite{friedman2001greedy,natekin2013gradient}.

In this role, TreeNet complements rather than replaces the mechanistic model. The BPM specifies the dynamical rules and computational interpretation, whereas TreeNet summarizes how those rules organize accessible coding regimes across a multidimensional parameter space. This division of labor is useful when the goal is not only to simulate a model, but also to identify which parameters are most predictive of transitions between different computational regimes. At the same time, TreeNet remains a predictive tool: it identifies statistical structure in the BPM-generated dataset, but it does not by itself establish causal mechanism. Mechanistic interpretation must therefore remain grounded in the equations, implementation, and direct simulation outputs of the BPM.

The present study has several limitations. First, the BPM is a reduced two-compartment model and therefore cannot capture the full morphological and biophysical complexity of real pyramidal neurons. In particular, the dendritic compartment represents an effective integrative unit rather than an anatomically explicit arbor, and the active coupling terms provide reduced descriptions of cross-compartment interactions rather than detailed channel-level mechanisms. Second, the multiplexing metric used here is model-specific: it quantifies how strongly event output tracks somatic input and how strongly burst-related output tracks dendritic input within the chosen stimulation protocol. This makes it a useful operational measure for the present parameter-space analysis, but not a universal measure of coding capacity across all neuronal models or experimental settings. Third, the TreeNet analysis used a phase-excluded dataset. This choice allowed the analysis to focus on input amplitudes, noise level, and active coupling parameters under a fixed input-timing protocol, but it also means that the present response surface does not address how phase relationships between somatic and dendritic inputs reshape the multiplexing landscape. Fourth, although the TreeNet analysis reveals nonlinear interactions and predictor hierarchy, its conclusions remain limited by the sampled parameter regime, the sampling design, and the finite size of the compiled simulation dataset. Finally, the present study was based entirely on simulated data, and the inferred parameter hierarchy therefore requires further evaluation in more detailed multicompartment models or experimentally constrained datasets.

The regression-model comparison should also be interpreted with appropriate caution. It was intended as a practical model-selection analysis rather than a fully optimized machine-learning benchmark. Different validation schemes, hyperparameter searches, or response-surface estimators could change the exact ranking of predictive performance. However, the present comparison supports the main methodological conclusion that nonlinear ensemble models are better suited than linear or single-tree alternatives for approximating the BPM parameter--multiplexing relationship in this dataset.

These limitations point naturally to several extensions. One direction would be to test whether the parameter hierarchy identified here remains stable under alternative input statistics, including different temporal structures, broader phase relationships, or different noise regimes. A second direction would be to evaluate the robustness of the response-surface conclusions under alternative validation schemes or additional interpretable estimators. A third step would be to examine whether the inverse relationship between multiplexing and voltage correlation persists in more detailed multicompartment models or under experimentally constrained parameter choices. Such extensions would help determine which features of the present results reflect candidate principles of compartmental coding and which depend on the specific architecture and operating range of the BPM.

Overall, our results support a simple but important interpretation of multiplexed coding in the burst-propagation model. Multiplexing is not maximized by the strongest possible soma--dendrite interaction, nor by complete compartmental independence. Instead, it is supported by a constrained intermediate regime in which dendritic and somatic compartments remain partially coordinated yet functionally distinguishable. By combining mechanistic simulation with interpretable response-surface modeling, this study provides a compact framework for identifying such regimes and for understanding how input strength, noise, and active cross-compartment coupling jointly organize the coding landscape of reduced neuron models.
%----------------------------------------------------------------------
\section{Conclusion}

This study examined how input strength and cross-compartment coupling shape spike--burst multiplexing in a reduced two-compartment burst-propagation model. The analysis showed that, within the sampled phase-excluded BPM parameter space, multiplexing is organized by a structured nonlinear parameter landscape rather than by any single control parameter in isolation. In the fitted TreeNet response surface, active coupling to the dendrite $c_d$, dendritic input amplitude $I_{d,0}$, and active coupling to the soma $g_s$ were the dominant predictors of the multiplexing metric, with relative importance values of 100, 85.3, and 84.7, respectively.

High multiplexing was associated with a constrained intermediate regime rather than with maximal cross-compartment interaction. The most favorable operating region was characterized by low-to-moderate active coupling to the dendrite ($c_d<1500$) and intermediate dendritic input strength ($I_{d,0}\in[200,500]$ pA). In contrast, excessively strong cross-compartment coordination was associated with reduced multiplexing. This interpretation was further supported by the negative relationship between the multiplexing metric and soma--dendrite voltage correlation ($r=-0.58$), suggesting that excessive voltage co-fluctuation can reduce the separability of event- and burst-related coding channels within the BPM.

Methodologically, the model comparison showed that nonlinear ensemble methods captured the BPM parameter--multiplexing relationship more effectively than linear or single-tree alternatives. Although Random Forests achieved the highest predictive accuracy, TreeNet was selected for the main response-surface analysis because it combined competitive predictive performance with interpretable variable-importance, partial-dependence, and interaction summaries. Thus, interpretable machine learning complemented the mechanistic BPM by summarizing how simulated parameter configurations jointly organize multiplexing performance, while the mechanistic interpretation remained grounded in the model itself.

Overall, these findings support a constrained interpretation of spike--burst multiplexing in the BPM. Multiplexing is not maximized by complete compartmental independence or by the strongest possible soma--dendrite interaction. Instead, it is favored by an intermediate regime in which dendritic and somatic compartments remain partially coordinated yet functionally distinguishable. This framework provides a basis for future work testing whether the same balance between communication and separation persists in more detailed multicompartment simulations, experimentally constrained models, or recordings that probe compartmentalized neuronal computation.

\section*{Data and code availability}
The phase-excluded TreeNet dataset used for the main analysis is provided as Supplementary Data 1. 
The original compiled table contained 1000 simulated parameter configurations; rows with undefined correlation-based output metrics were excluded before TreeNet fitting, leaving 990 complete observations. 
Additional implementation details, including default parameter values, input settings, event and burst definitions, and TreeNet settings, are provided in the Supplementary Information. 
Simulation and analysis scripts are available at \url{https://github.com/lunarAppulse/multiplexing-treenet.git}.

\bibliographystyle{unsrt}
\bibliography{ref}
\end{document}